\documentclass[11pt]{article}
\usepackage[margin=1in]{geometry}
\usepackage[T1]{fontenc}
\usepackage{newtxtext,newtxmath}
\usepackage{microtype}
\usepackage[american]{babel}
\usepackage{csquotes}
\usepackage{amsmath}
\usepackage{booktabs}
\usepackage{graphicx}
\usepackage{tikz}
\usetikzlibrary{arrows.meta,positioning,fit,backgrounds}
\usepackage[numbers,sort&compress]{natbib}
\usepackage{xurl}
\usepackage[hidelinks]{hyperref}
\usepackage[font=small,labelfont=bf]{caption}

\newcommand{\code}[1]{\texttt{#1}}

\title{Hotness Fragmentation Limits Linux Proactive Reclaim: An Experimental Study of Object Placement, zswap, and cgroup~v2 \code{memory.reclaim}}
\author{Lin Ju\\
  College of Engineering, Northeastern University
}
\date{November 27, 2026}

\begin{document}
\maketitle

\begin{abstract}
Data centers reclaim memory from running jobs to fit more work on each server, but Linux decides what to reclaim one 4~KiB page at a time while applications use memory one small object at a time. \citet{banakar2026obase} call the resulting waste \emph{hotness fragmentation}: a single frequently used object keeps an entire page resident, together with the cold bytes around it. This paper measures how much memory that costs a stock Linux kernel. A purpose-built C workload places the same number of hot 64-byte objects in a 4~GiB arena either scattered at random or packed contiguously, and a driver reclaims memory in steps through cgroup~v2 \code{memory.reclaim} into zswap with disk writeback disabled. Across 36 runs (two layouts, hot sets of 1\%, 5\% and 20\%, lz4 and zstd compressors, three repetitions), packing saved 40.0--69.7\% of memory, while scattering saved 0--37.0\%. At a 5\% hot set the gap was 48.0\% against 1.9\% with lz4. With the compression ratio measured from zswap's counters, savings matched a simple model, the fraction of pages holding no hot object times one minus the inverse compression ratio, to within one percentage point in every configuration, and to within 0.02 points when measured against the arena alone. Reclaiming cold pages caused no lasting slowdown; reclaiming beyond them evicted hot pages that faulted straight back in, costing a median 1.3--2.7 times the baseline loop time while saving nothing. Two validity problems found during pilot runs, swap readahead and shared-cache timing noise, are reported with their fixes.
\end{abstract}


\section{Introduction}

Memory is one of the largest costs in a modern data center. \citet{banakar2026obase} report that DRAM often accounts for half of server capital expense, and \citet{kumar2026tierscape} put memory at 33--50\% of total cost of ownership. Because memory, more than processor time, usually limits how many jobs fit on a machine, operators proactively take memory back from running jobs and move it to cheaper tiers such as compressed RAM \citep{patel2026mdk}. Google's far-memory system compresses cold pages in software \citep{lagarcavilla2019farmemory}, and Meta's Transparent Memory Offloading moves them to compressed memory or SSD \citep{weiner2022tmo}.

The savings these systems achieve in practice are modest. \citet{banakar2026obase} note that Google offloaded about 20\% of infrequently accessed data and Meta 20--32\%, even though only 1.7--21.3\% of the bytes in six Google workloads were accessed during their traces. The gap comes from a mismatch of granularity. Applications use memory as objects of a few dozen to a few thousand bytes, but the operating system tracks activity per page, usually 4~KiB. An allocator that places objects without regard to how often they will be used mixes hot and cold objects on the same pages. A single hot object then makes its whole page look active, and the cold bytes on that page cannot be reclaimed. \citet{banakar2026obase} name this effect hotness fragmentation and show that in production traces, 70--90\% of the bytes on pages the kernel considers active are never touched.

Their system, OBASE, fixes the layout by moving hot objects together at run time. That evaluation uses production-scale workloads and several reclamation back ends. This paper asks a narrower question that a course-scale experiment can answer cleanly: on a stock Linux kernel, using only standard mechanisms, how much more memory can proactive reclaim recover when hot objects are packed together instead of scattered, and at what performance cost?

To answer it, I built a controlled experiment on a single cloud virtual machine. A C workload allocates a 4~GiB arena of 64-byte objects and repeatedly touches a configurable hot subset. Only the placement of that subset changes between the two layouts. A driver reclaims memory in fixed steps through the cgroup~v2 \code{memory.reclaim} interface into zswap, the kernel's compressed swap cache, and records memory use and loop timing after each step.

The paper makes four contributions:
\begin{enumerate}
  \item A reproducible measurement of hotness fragmentation on stock Linux: across 36 runs, packing let the kernel reclaim 40.0--69.7\% of memory, against 0--37.0\% for the same objects scattered.
  \item A simple analytical model, (fraction of pages with no hot object) $\times$ (1 $-$ 1/compression ratio), which, with the compression ratio measured from zswap's counters, predicts every measured saving to within one percentage point, or 0.02 points measured against the arena alone.
  \item A characterization of the cost: reclaiming cold memory was free in steady state, while reclaiming past it caused hot pages to cycle through zswap, slowing the workload by a median 1.3--2.7 times while saving nothing.
  \item Two methodological pitfalls found during pilot runs, swap readahead and shared-cache timing noise, with the evidence that exposed them and the controls that removed them.
\end{enumerate}

\section{Background}

\subsection{Page-Granular Reclaim}

Linux manages physical memory in pages, 4~KiB on x86-64 unless huge pages are used. To decide which pages are cold, the kernel relies on the accessed bit that the processor sets in a page-table entry whenever the page is read or written. Reclaim periodically inspects and clears these bits and ages pages through its least-recently-used lists; recent kernels use a multi-generational LRU for this. The mechanism sees one bit per page. It cannot tell whether a page was touched for 64 bytes or for all 4,096.

Anonymous memory, such as a program's heap, has no file behind it, so reclaiming it means writing it to swap. When a reclaimed page is used again, a page fault brings it back, which is called a refault.

\subsection{Hotness Fragmentation and Page Utilization}

\citet{banakar2026obase} define per-page utilization as the fraction of a touched page's bytes that are actually accessed during a time window, and aggregate page utilization as total accessed bytes divided by the total size of touched pages. They measured it by counting unique 64-byte cache lines touched per page. Low utilization means pages look hot to the kernel while most of their bytes are cold. In their Google traces, the most fragmented workloads had a median per-page utilization near 3\%, and even at 4~KiB, about 80\% of pages in two workloads fell below 20\% utilization \citep{banakar2026obase}. This experiment computes the same metric for each layout.

\subsection{Proactive Reclaim With cgroup v2}

Control groups (cgroups) let Linux account and limit resources for a set of processes. The cgroup~v2 memory controller exposes \code{memory.current}, the memory charged to the group, and \code{memory.stat}, a breakdown that includes anonymous memory and zswap usage. Writing a size to \code{memory.reclaim} asks the kernel to reclaim that much from the group; the write fails with an error when the kernel cannot reclaim the full amount \citep{kernel-cgroupv2}. This is the interface proactive reclaimers such as Meta's TMO build on \citep{weiner2022tmo}.

\subsection{zswap}

zswap is a compressed cache in front of a swap device. A page on its way to swap is compressed and kept in a RAM pool, so a later refault costs a decompression of a few microseconds instead of a disk read \citep{kernel-zswap}. The compressed pool is still RAM and is charged to the cgroup, so the net saving from reclaiming a page is its size minus its compressed size. zswap supports several compressors. This study compares lz4, which is fast, with zstd, which compresses better but costs more processor time; \citet{kumar2026tierscape} study this trade-off across multiple compressed tiers.

\subsection{Memory Performance Curves}

\citet{patel2026mdk} frame data-center reclamation as maximizing memory savings subject to a performance objective, and summarize a policy by its memory performance curve: memory saved plotted against the performance cost of saving it. This paper's main figure is a simplified version of that curve, with memory saved on one axis and slowdown of the workload's hot loop on the other.

\section{Research Question and Model}

The research question is: \textbf{does packing hot objects together let the Linux kernel reclaim more memory, at the same performance cost, than leaving the same objects scattered?} Because reclaim acts on whole pages, the answer can be predicted before running anything, and the experiment then tests the prediction.

\subsection{A Model of Reclaimable Memory}

Consider an arena of 4~KiB pages, each holding $k = 64$ objects of 64 bytes, where a fraction $h$ of all objects is hot. A page can only be reclaimed without later refaulting if none of its objects is hot. Call the fraction of such pages $C$.

In the packed layout, the hot objects fill a contiguous region at the start of the arena, so $C$ is simply the cold share of the arena. In the scattered layout, each object is hot with probability $h$ independently of its neighbours, so a page is entirely cold only if all 64 of its objects are cold:
\begin{equation}
  C_{\text{packed}} = 1 - h, \qquad C_{\text{scattered}} = (1 - h)^{k}, \quad k = 64.
\end{equation}

Reclaimed pages are not freed outright: zswap keeps them in RAM in compressed form, and that RAM is still charged to the cgroup. If $r$ is the compression ratio (uncompressed size divided by compressed size), reclaiming a page saves a fraction $1 - 1/r$ of it. The predicted maximum saving $S$ is therefore
\begin{equation}
  S = C \times \left(1 - \frac{1}{r}\right).
\end{equation}

The scattered term shrinks very fast. At $h = 1\%$, 52.6\% of pages are entirely cold; at 5\%, only 3.7\%; at 20\%, effectively none (about one page in 1.6 million). The packed layout keeps 99\%, 95\% and 80\% of pages cold at the same three hot fractions.

The same reasoning predicts page utilization. Packed hot pages are full of hot objects, so their utilization is close to 100\%. A scattered page that holds at least one hot object holds, on average, $64h / (1 - (1 - h)^{64})$ hot objects out of 64 slots, so the scattered utilization is $h / (1 - (1 - h)^{64})$: about 2.1\%, 5.2\% and 20.0\% at the three hot fractions.

\subsection{Hypotheses}

\begin{description}
  \item[H1 (memory).] At every hot fraction, packing lets the kernel reclaim more memory than scattering, and the gap widens as the hot fraction grows.
  \item[H2 (model).] Measured savings follow $S = C \times (1 - 1/r)$, with $r$ measured from zswap's own counters.
  \item[H3 (cost).] Reclaiming entirely cold pages causes no lasting slowdown, because those pages are never touched again. Asking for more than the cold pages forces the kernel to evict hot pages, which refault immediately, adding cost without adding savings.
  \item[H4 (compressor).] zstd saves more memory than lz4 because it compresses better, but each reclaim and each refault costs more processor time.
\end{description}

\section{Methodology}

\begin{figure}[t]
  \centering
  {\linespread{1}\selectfont
  \begin{tikzpicture}[
      font=\footnotesize,
      box/.style={draw, rounded corners=3pt, align=left, inner sep=5pt, text width=#1},
      box/.default=3.7cm,
      arr/.style={-{Stealth[length=5pt]}, thick, draw=black!60},
      lbl/.style={font=\scriptsize, text=black!70, align=center}]
    \node[box] (driver) {\textbf{Driver (Python)}\\CPU 0, outside cgroup\\sends timing commands\\reads \code{memory.current}\\and \code{memory.stat}};
    \node[box=4.1cm, right=2.6cm of driver, fill=blue!8, draw=blue!70!black, thick] (wl) {\textbf{Workload (C11)}\\CPU 1\\4 GiB arena, 64 B objects\\scattered or packed\\hot loop never stops};
    \node[box=3.5cm, right=1.2cm of wl] (zs) {\textbf{zswap pool}\\compressed in RAM\\lz4 or zstd\\charged to the cgroup};
    \begin{scope}[on background layer]
      \node[draw, rounded corners=4pt, fill=black!4, inner xsep=8pt, inner ysep=10pt, fit=(wl)(zs), yshift=7pt] (cg) {};
    \end{scope}
    \node[anchor=north west, font=\footnotesize\bfseries, inner sep=4pt] at (cg.north west) {cgroup memexp: all memory is charged here};
    \node[box=3.5cm, below=1.3cm of zs, dashed] (swap) {\textbf{Swap file, 6 GiB}\\slots only,\\never written to};
    \coordinate (a) at ([yshift=8pt]driver.east);
    \coordinate (b) at ([yshift=-14pt]driver.east);
    \draw[arr] (a) -- node[lbl, above] {timed passes} (a -| wl.west);
    \draw[arr] (b) -- node[lbl, below] {\code{memory.reclaim}\\128 MiB a step} (b -| cg.west);
    \draw[arr] ([yshift=8pt]wl.east) -- node[lbl, above] {reclaim} ([yshift=8pt]zs.west);
    \draw[arr] ([yshift=-8pt]zs.west) -- node[lbl, below] {refault} ([yshift=-8pt]wl.east);
    \draw[arr, dashed] (zs.south) -- node[lbl, right] {writeback off} (swap.north);
  \end{tikzpicture}\par}
  \caption{Experiment Setup. The driver runs outside the cgroup and asks the kernel to reclaim from it. Reclaimed pages move into the zswap pool, which stays in RAM and is charged to the same cgroup; with writeback disabled, nothing reaches the swap file.}
  \label{fig:setup}
\end{figure}
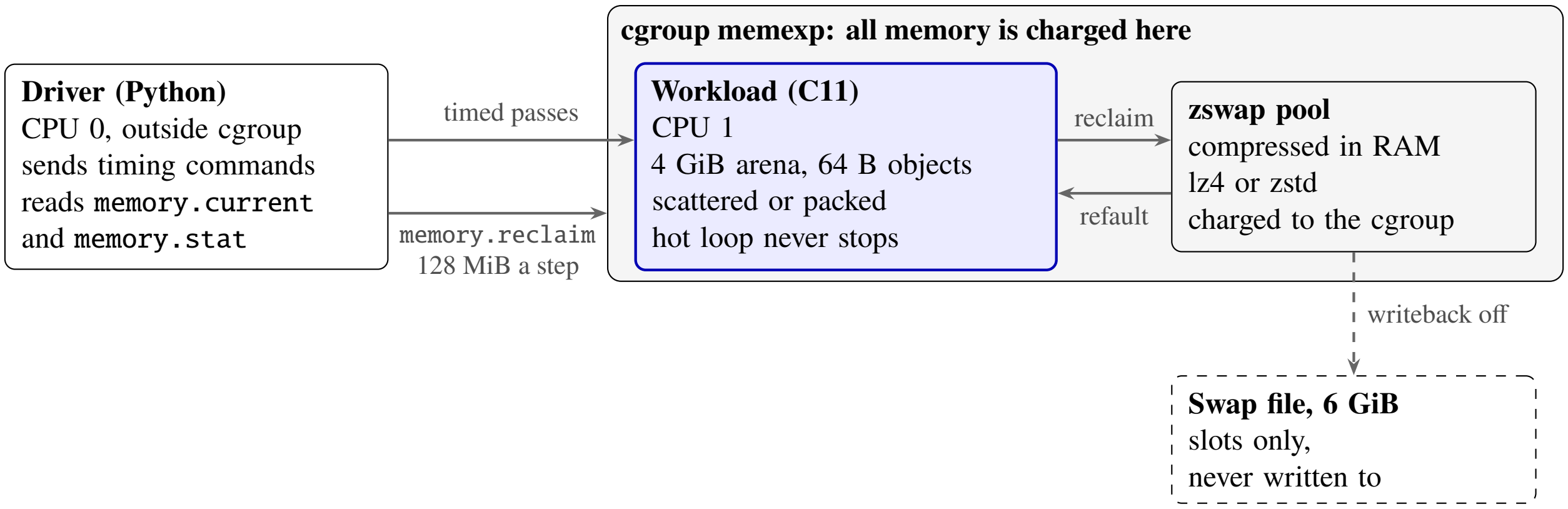

The experiment has two programs: a workload that owns the memory and a driver that reclaims it and takes measurements. Figure~\ref{fig:setup} shows how they fit together. All code, configuration and raw results are kept in one repository, and every run can be reproduced from its recorded parameters.

\subsection{Workload}

The workload is a short C11 program with no external dependencies. It allocates one 4~GiB arena with \code{mmap} (private, anonymous) rather than \code{malloc}, so that it controls exactly where every object lives, and marks the arena with \code{madvise(MADV\_NOHUGEPAGE)} so that it is always managed in 4~KiB pages. The arena holds 67,108,864 objects of 64 bytes, 64 per page, across 1,048,576 pages.

Before measuring, the workload writes every object, which also faults in every page. The fill data is compressible but varied: an all-zero or single-value page would be stored specially by zswap, and random bytes would not compress at all, either of which would distort the results.

A fraction $h$ of the objects is marked hot, in one of two layouts:
\begin{itemize}
  \item \textbf{Scattered:} hot objects are chosen uniformly at random across the arena with a fixed seed, so most pages hold at least one.
  \item \textbf{Packed:} hot objects occupy one contiguous region at the start of the arena.
\end{itemize}

Both layouts have the same arena, the same data and the same number of hot objects; only placement differs. The workload's hot loop repeatedly reads and writes every cache line of every hot object and times each pass with \code{clock\_gettime(CLOCK\_MONOTONIC)}. The loop never stops: between passes it checks its standard input for commands from the driver, such as \enquote{run $N$ timed passes and report the median.} Keeping the loop running is essential, because hot pages must keep refreshing their accessed bits while the kernel decides what to reclaim.

\subsection{Driver and Reclaim Loop}

The driver is a Python script. It starts the workload inside the experiment cgroup \emph{before} the workload allocates anything, so that every page is charged to that cgroup, and pins it to CPU~1 with \code{taskset}. The driver itself stays outside the cgroup on the other CPU. For each run it then:
\begin{enumerate}
  \item Records a baseline: the cgroup's memory use and the median pass time with no reclaim.
  \item Writes 128~MiB to \code{memory.reclaim}.
  \item Waits 2 seconds while the hot loop keeps running, so that any evicted hot pages can fault back in.
  \item Records \code{memory.current}, the relevant \code{memory.stat} counters (anonymous memory, zswap pool size, original size of the pages in zswap, zswap loads and stores, refaults, writeback) and a fresh median pass time.
  \item Repeats from Step 2 until the kernel refuses a reclaim request, the slowdown exceeds 3 times the baseline, 98\% of memory has been reclaimed, or 40 steps have run.
\end{enumerate}
After each run the driver stops the workload and checks that the cgroup is empty before starting the next.

\subsection{Metrics}

\begin{itemize}
  \item \textbf{Memory saved:} $1 - $ \code{memory.current} / baseline \code{memory.current}. Because the cgroup is charged for the compressed pool, this is the net saving.
  \item \textbf{Steady-state slowdown:} median pass time after the 2-second settle, divided by the baseline median.
  \item \textbf{Interval slowdown:} mean pass time over the whole reclaim-and-settle window, divided by the same mean measured over a window with no reclaim. Unlike the steady-state measure, it includes the cost of refaults while they happen.
  \item \textbf{Page utilization:} accessed bytes on pages holding at least one hot object, divided by the size of those pages, as defined by \citet{banakar2026obase}.
  \item \textbf{Compression ratio:} the original size of the pages in zswap divided by the pool's compressed size, both from \code{memory.stat}.
\end{itemize}

\subsection{Environment}

All runs used one Amazon EC2 m5.large virtual machine (2 vCPUs, 8~GiB RAM, Intel Xeon Platinum 8259CL with a 35.75~MiB L3 cache), provisioned with Terraform. Burstable instance types were avoided because CPU-credit throttling distorts timing. The software was Ubuntu 24.04 with Linux kernel 7.0.0-1018-aws, cgroup~v2, and the multi-generational LRU enabled. Transparent huge pages were disabled system-wide. zswap was enabled with a 50\% pool limit in front of a 6~GiB swap file. The zswap shrinker and per-cgroup zswap writeback (\code{memory.zswap.writeback = 0}) were both disabled, so no reclaimed page ever reached the disk; the writeback counter stayed at zero in every run. Swap readahead was disabled (\code{vm.page-cluster = 0}) for the reason given in the next section.

\subsection{Run Matrix}

The matrix crossed two layouts, three hot fractions (1\%, 5\% and 20\%) and two compressors (lz4 and zstd), with three repetitions each: 36 runs. The random seed depends only on the repetition number, so within a repetition every layout and compressor sees the same data and the same scattered set, which makes the comparisons paired. Run order was shuffled with a fixed seed to spread any slow drift across configurations. The full matrix took 1 hour 57 minutes. Each run wrote one CSV row per step plus a metadata file recording the kernel version, every zswap parameter, the CPU model and cache size, and hashes of the code and configuration.

\section{Validity Controls From Pilot Runs}

Two problems surfaced in short pilot runs on a 256~MiB arena before the main matrix. Both would have biased the comparison, and both were fixed before collecting the reported data. The evidence for each is kept with the results.

\subsection{Swap Readahead Pulled Cold Pages Back In}

In the first pilot, the scattered layout initially saved 1.8\% of memory, close to the model's prediction, but the saving then drained away over 40 steps until it reached $-0.2\%$. Meanwhile the zswap pool shrank from 4.41~MiB to 0.80~MiB. The cold pages are never touched by the hot loop, so something else was bringing them back.

The cause was swap readahead. When a page faults in from swap, Linux by default also reads in neighbouring swap entries, $2^3 = 8$ pages, on the bet that they will be needed soon \citep{kernel-sysctl-vm}. In the scattered layout, a hot page that is evicted and refaults has cold neighbours, so every refault decompressed several cold pages and put them back in RAM. The packed layout barely suffers, because its hot pages sit next to other hot pages.

Setting \code{vm.page-cluster = 0} makes each fault read a single page. With that change, the scattered pilot held its saving at 1.6--2.0\% across all 40 steps and the pool stayed near 5--6~MiB, while the packed result did not change (47.6\% in both pilots). Readahead is a reasonable default for disk-backed swap, but for a compressed in-memory cache it mostly undoes reclaim, and here it penalized one layout more than the other.

\subsection{Shared-Cache Noise Distorted Timing}

The second problem was timing. In both pilots, the scattered layout's pass time jumped between three levels, about 1.0, 1.7 and 3.6~ms, so that some steps appeared up to three times \emph{faster} than the baseline. A control run with no cgroup and no reclaim at all showed the same three levels, so reclaim was not the cause.

\begin{figure}[t]
  \centering
  \includegraphics[width=\linewidth]{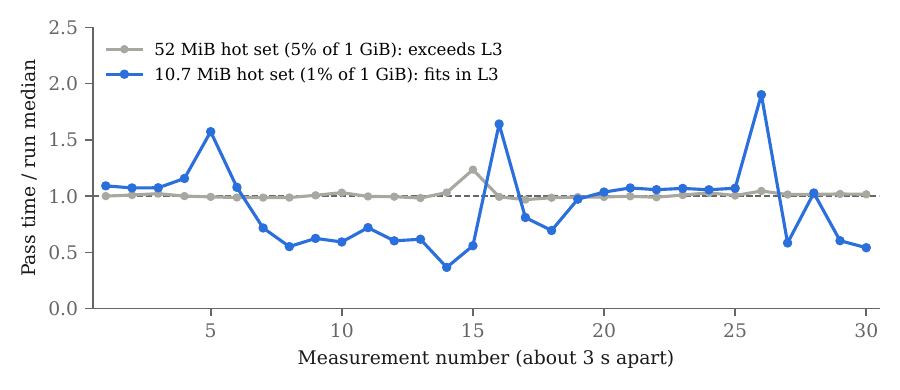}
  \caption{Pass Time Without Any Reclaim, for a Hot Set That Fits in L3 and One That Does Not. Two back-to-back runs of the scattered layout on the pilot m5.large (Xeon 8175M, 33~MiB L3), with no cgroup and no reclaim. Each line is pass time divided by that run's median. The 52~MiB hot set (5\% of a 1~GiB arena) stays flat; the 10.7~MiB hot set (1\%) jumps between levels, with a maximum 5.2 times its minimum.}
  \label{fig:l3}
\end{figure}

The pattern pointed at the processor's last-level cache. The pilot machine's 33~MiB L3 is shared by every core on the chip, and an m5.large owns only one of them; the rest serve other tenants. When the scattered hot set is small enough to fit in L3, its speed depends on how much of the cache the neighbours leave free. A second control on a 1~GiB arena tested this directly, running two hot fractions back to back (Figure~\ref{fig:l3}).

The larger hot set stayed within about 4\% of its median, while the smaller one swung over a 5.2-fold range in the same few minutes. Renting a whole processor socket would remove the neighbours, but at roughly 24 times the hourly price, and the account's access policy did not permit it. Instead the arena was enlarged to 4~GiB, so that even the 1\% hot set (about 41~MiB) is larger than L3 and is always served from main memory. A follow-up control on the machine used for the matrix measured the 4~GiB, 1\% configuration at 13.6--16.2~ms over 60 measurements, a maximum-to-minimum ratio of 1.19. In the matrix itself, scattered baselines for the same configuration ranged from 12.6 to 15.1~ms across six runs.

The larger arena required two further adjustments. Reclaim steps grew from 64 to 128~MiB so that 40 steps could reach the limit of cold memory. And because disk writeback was disabled, every reclaimed page had to fit in zswap, which needs a swap slot per stored page and room in the compressed pool, so the swap file grew to 6~GiB and the pool limit to 50\% of RAM. The driver checks both before starting and refuses to run if either is too small.

\section{Results}

All 36 runs completed. None reported an error, and zswap writeback stayed at zero throughout, so every reclaimed page stayed in compressed RAM. The memory saved by a configuration was identical across its three repetitions to within 0.1 percentage point; only timing varied between repetitions.

\subsection{Packing Multiplies Reclaimable Memory}

\begin{figure}[t]
  \centering
  \includegraphics[width=\linewidth]{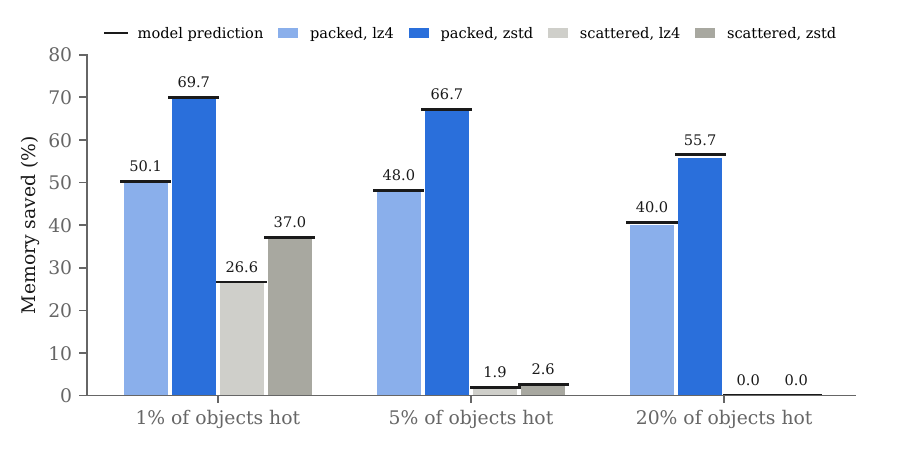}
  \caption{Memory Saved per Configuration, Measured Against the Model's Prediction. Net memory saved when cold pages run out, median of three runs, on m5.large (Xeon 8259CL). Blue bars are the packed layout and grey bars the scattered layout; lighter shades are lz4 and darker shades zstd. The black tick on each bar is the model $S = C \times (1 - 1/r)$ with $r = 2.03$ (lz4) and $3.40$ (zstd).}
  \label{fig:saved}
\end{figure}

Packing let the kernel reclaim far more memory at every hot fraction (Figure~\ref{fig:saved}), supporting H1. With lz4, the packed layout saved 50.1\%, 48.0\% and 40.0\% at hot fractions of 1\%, 5\% and 20\%, against 26.6\%, 1.9\% and 0.0\% for the scattered layout. With zstd the packed layout saved 69.7\%, 66.7\% and 55.7\%, and the scattered layout 37.0\%, 2.6\% and 0.0\%. The gap widens sharply with the hot fraction: at 1\% the scattered layout still has half its pages entirely cold, at 5\% it has almost none, and at 20\% every page holds a hot object.

Measured page utilization matched the model as well: 2.1\%, 5.2\% and 20.0\% for the scattered layout and 100.0\% for the packed layout at all three hot fractions. In OBASE's terms, the scattered layout at 5\% looks to the kernel like an almost fully active 4~GiB working set, although only 5\% of its bytes are ever touched.

\subsection{The Model Predicts Every Result}

The compression ratios measured from zswap's counters were 2.03 for lz4 and 3.40 for zstd, with no difference between layouts. Plugging these into $S = C \times (1 - 1/r)$ predicts all twelve configurations to within one percentage point, supporting H2. The largest gap was 0.81 points, for packed at 20\% with zstd. Every measured value fell slightly \emph{below} its prediction, by more where the hot set was larger. The cause is the baseline. Besides the 4~GiB arena, the cgroup is charged for 11, 21 and 60~MiB of other memory at the three hot fractions, mostly the workload's list of hot objects and the arena's page tables, and none of it is reclaimed. Measured against the arena alone, every saving matches its prediction to within 0.02 percentage points.

Only the layout term $C$ is a genuine prediction; the compression ratio $r$ comes from the same runs. The fit therefore tests the layout model, and it shows that the kernel reclaimed exactly the pages that held no hot object and essentially nothing else. One hot 64-byte object anywhere on a page was enough to keep all 4~KiB of it resident.

\subsection{Reclaim Has Two Phases}

The step-by-step records show two distinct phases in every run that had cold memory to give (Table~\ref{tab:phases}), supporting H3.

\textbf{Phase 1: reclaiming cold pages.} Each 128~MiB request removed 128~MiB of anonymous memory and added its compressed size to the pool. Almost no page faulted back in, because the hot loop never touches those pages. Steady-state slowdown stayed at about 1.00. The interval slowdown was 4--11\% for the packed layout and 13--23\% for the scattered layout, which reflects compression work running during the window (see Limitations).

\textbf{Phase 2: cold pages exhausted.} Once no entirely cold page was left, memory use stopped falling, but the kernel kept satisfying requests by evicting hot pages. About 32,800 pages faulted back in per step, almost exactly the 32,768 pages in a 128~MiB request. Every evicted page returned within the settle window, so steady-state slowdown stayed near 1.00, while the median interval slowdown rose to 1.3--2.7 times the baseline, with single steps reaching 3.5. The \code{memory.reclaim} interface reported success for nearly all of these requests. In the scattered 20\% runs it reported 40 successful steps that saved nothing.

\begin{table}[t]
  \caption{Median Behaviour per Reclaim Step, by Phase (All Hot Fractions Pooled)}
  \label{tab:phases}
  \centering
  \small
  \begin{tabular}{llcccc}
    \toprule
     & & \multicolumn{2}{c}{Interval slowdown} & \multicolumn{2}{c}{Reclaim time per step (ms)} \\
    \cmidrule(lr){3-4}\cmidrule(lr){5-6}
    Layout & Compressor & Phase 1 & Phase 2 & Phase 1 & Phase 2 \\
    \midrule
    Packed    & lz4  & 1.04--1.06 & 1.31--1.34 & 572--585     & 1,021--1,202 \\
    Packed    & zstd & 1.08--1.11 & 1.71--1.95 & 2,045--2,100 & 3,872--5,342 \\
    Scattered & lz4  & 1.13--1.23 & 1.64--2.31 & 568--1,300   & 1,900--5,278 \\
    Scattered & zstd & 1.16       & 2.20--2.70 & 1,883        & 5,061--12,273 \\
    \bottomrule
  \end{tabular}
  \par\smallskip{\footnotesize\textit{Note.} Ranges span the three hot fractions. The scattered layout has no phase 1 at a 20\% hot fraction, and almost none at 5\% with zstd.\par}
\end{table}

The driver stopped 8 runs because the interval slowdown passed 3 times the baseline, and 2 scattered 1\% runs because the kernel gave up on a request, after spending up to 25 seconds trying. The other 26 runs ran all 40 steps. Every stop happened in phase 2, so all three stop reasons mark the same event: the end of the cold memory.

Phase 2 was also more expensive for the scattered layout, at a median 1.6--2.7 times the baseline against 1.3--2.0 for packed, and its reclaim requests took longer. A plausible explanation is the amount of hot memory the kernel must scan and age: about 500,000 pages for the scattered layout at 1\%, against about 10,000 for the packed layout.

\subsection{Memory Performance Curves}

\begin{figure}[t]
  \centering
  \includegraphics[width=\linewidth]{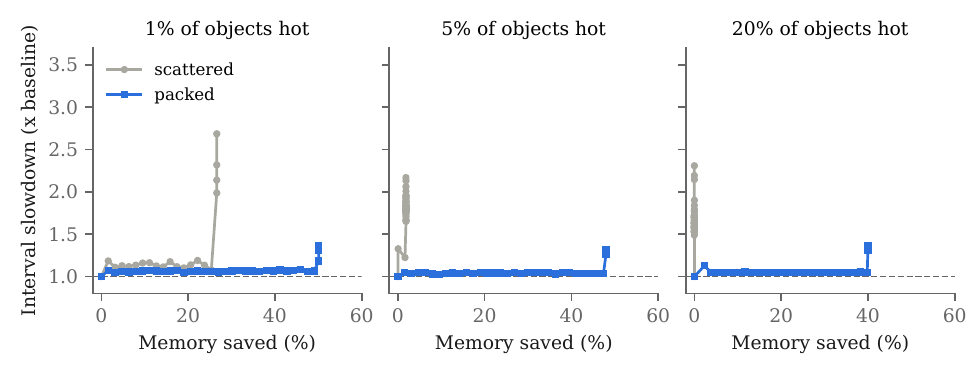}
  \caption{Memory Performance Curves With lz4. Memory saved against interval slowdown, median of three runs per step, faceted by hot fraction. Drawn by \code{make\_figures.py} from the 36-run matrix (the same data as \code{analysis/plot.py --metric interval}).}
  \label{fig:mpc}
\end{figure}

Figure~\ref{fig:mpc} combines the two measures into memory performance curves in the style of \citet{patel2026mdk}. Each packed curve runs flat along the baseline out to its full saving and then rises vertically. The scattered curves rise at a much smaller saving, or immediately when there is no cold memory. Because the steady-state slowdown stays near 1.00 everywhere, the interval slowdown is the measure that shows the cost; the steady-state version of the figure is flat for both layouts.

\subsection{Compressor Trade-Off}

zstd compressed the same data 1.7 times better than lz4 (3.40 against 2.03), which raised every saving by roughly 40\% in relative terms: from 50.1\% to 69.7\% for packed at 1\%, for example. It also cost more processor time, supporting H4. A 128~MiB reclaim step took about 2.0 seconds with zstd against 0.57 seconds with lz4, and phase 2 cost more because decompression is slower, with interval slowdowns of 1.71--1.95 against 1.31--1.34 for the packed layout. This is the trade-off between compression density and access latency that motivates multi-tier compressed memory \citep{kumar2026tierscape}.

\subsection{Packing Also Speeds Up the Hot Loop}

Packing made the workload faster before any reclaim. Averaged over six runs each, the packed hot loop took 3.3~ms per pass at 1\% against 14.2~ms scattered (4.2 times faster), 20.3~ms against 55.9~ms at 5\% (2.8 times), and 81.3~ms against 170.9~ms at 20\% (2.1 times). Packed hot objects share pages, so the loop needs far fewer address-translation entries and reads memory sequentially, which the hardware prefetcher can anticipate. Because each layout's slowdown is measured against its own baseline, this speedup does not appear in the curves, but it means that, in absolute terms, the packed layout was both smaller and faster.

\section{Discussion}

\subsection{Placement, Not Policy, Sets the Ceiling}

The central finding is that object placement fixed how much memory reclaim could recover, before any reclaim policy came into play. The kernel's choice of victims was near-perfect in a narrow sense: it found and compressed every entirely cold page, and the model built on that assumption matched the measurements to within one percentage point. Yet the scattered layout at a 5\% hot fraction gave back less than 2\% of its memory, because 96\% of its pages each held at least one hot object. No smarter choice among those pages could have done better, since evicting any of them only caused a refault.

This supports the separation that \citet{banakar2026obase} draw between the \emph{layout} problem and the \emph{reclamation} problem. Work on reclamation, deciding which pages to evict, when and to which tier, is bounded by the fraction of pages that are actually cold. The $(1 - h)^{64}$ term shows how harsh that bound is under random placement: it falls below 4\% once just one object in twenty is hot. Production heaps are not uniformly random, but OBASE's traces show utilization of hot pages near 3\% in the most fragmented workloads \citep{banakar2026obase}, which is the regime where the scattered layout here could reclaim almost nothing.

\subsection{The Cost of Overreaching Is Invisible to the Obvious Metric}

The second finding concerns how reclaim fails. Asking for more memory than the cold pages could supply did not return an error. The kernel evicted hot pages, they faulted straight back in, \code{memory.current} did not move, and \code{memory.reclaim} reported success. A reclaimer that judges progress by the success of its requests would keep paying the refault cost indefinitely; the scattered 20\% runs did exactly that for 40 steps. A reclaimer has to watch the outcome, memory actually saved or the refault rate, rather than the return code. Meta's TMO, for example, steers reclaim with pressure-stall information, which measures the time tasks lose waiting on memory, rather than with reclaim requests alone \citep{weiner2022tmo}.

The choice of slowdown metric matters just as much. The steady-state measure in the original design, the median pass time two seconds after each step, was near 1.00 in every configuration, because cold pages are never touched and hot pages are back within the settle window. Only the interval measure, which spans the reclaim itself, captured the cost of phase 2. Memory performance curves \citep{patel2026mdk} are only as informative as the performance measure on their axis, and for proactive reclaim that measure has to include the transient cost.

\subsection{Implications for Allocators and Systems}

For a system builder, the results suggest that hot and cold separation is worth more than tuning reclaim, wherever it is affordable. The packed layout saved 40--70\% of memory at no steady-state cost and was 2.1--4.2 times faster in absolute terms. Fully dynamic reorganization of the kind OBASE performs requires compiler and runtime support \citep{banakar2026obase}. Even simpler measures move toward the same result: separate allocation arenas for objects with known access patterns, or periodic compaction of long-lived data.

The compressor comparison adds a second lever that is independent of the first. zstd raised savings by about 40\% in relative terms at every layout, but more than tripled reclaim time and made refaults more expensive. Because the two levers multiply in the model, $C \times (1 - 1/r)$, improving placement also raises the value of a denser compressor: a better compressor applied to a scattered heap at 5\% hot gained 0.7 percentage points, while the same change gained 18.7 points on the packed heap.

\section{Limitations}

\textbf{A synthetic workload.} The workload is deliberately simple, so that only placement varies. Uniform random scattering is close to a worst case; real allocators group objects by size class and allocation time, which can produce partial, accidental packing. The hot set is also fixed for the life of each run, whereas \citet{banakar2026obase} show that object hotness in production shifts over time, which is why OBASE moves objects dynamically. The packed layout here is therefore an upper bound that assumes hot objects are known and grouped at no cost. It does not measure the cost of finding and moving them, which OBASE reports as 2--5\%.

\textbf{One machine type, one core.} All results come from one m5.large instance. Its two vCPUs are hyperthreads of a single physical core, so the driver, and the reclaim and compression work it triggers, ran on the workload core's sibling thread. That sharing likely inflates the phase 1 interval slowdown of 4--23\%, which would be smaller on a machine where the two run on separate cores. A larger instance type would have avoided this, but the account's access policy limited the study to m5.large. Absolute timings, such as reclaim time per step, are specific to this processor.

\textbf{Residual timing noise.} The 4~GiB arena removed the multi-level swings caused by the shared L3 cache, but did not make timing perfectly quiet. In phase 1, the steady-state slowdown of the scattered layout varied between 0.92 and 1.12 (5th to 95th percentile) around a true value of 1.00. A cost threshold as tight as 1.1 times the baseline therefore sits inside the noise for that layout. The memory results are unaffected, because they come from kernel accounting rather than timing.

\textbf{Model assumptions.} The model treats objects as independently hot and all pages as equally compressible. The first assumption holds by construction here. The second holds because the fill data was generated uniformly; real data compresses unevenly, so the compression term would vary from page to page, and $r$ would need to be measured per workload. More generally, the model explains where the savings come from but does not forecast compressibility: $r$ was measured from the same runs it helps explain.

\textbf{Scope of mechanisms.} The study used one reclaim interface (\code{memory.reclaim}), one tier (zswap in RAM, with writeback disabled) and one kernel with the multi-generational LRU enabled. It did not test reclaim under real memory pressure driven by \code{kswapd}, disk or SSD swap, CXL-attached memory, or multiple compressed tiers. The direction of the result should carry over, because every one of these mechanisms works at page granularity, but the size of the costs would differ.

\textbf{Repetitions.} Each configuration ran three times. That was enough for the memory results, which did not vary, but gives only a rough view of timing variance.

\section{Conclusion}

This study measured hotness fragmentation on a stock Linux kernel, with nothing more than a cgroup, zswap and the \code{memory.reclaim} interface. Moving the same hot objects from scattered to packed positions raised the memory the kernel could reclaim from 26.6\% to 50.1\% at a 1\% hot set, from 1.9\% to 48.0\% at 5\%, and from nothing to 40.0\% at 20\%, with lz4. A two-term model, the fraction of pages with no hot object times the net compression saving, predicted all twelve configurations to within one percentage point, or 0.02 points measured against the arena alone, with the compression ratio taken from zswap's counters. Reclaiming cold pages cost nothing in steady state. Reclaiming past them evicted hot pages that returned at once, costing a median of up to 2.7 times the baseline loop time while the interface still reported success.

Three lessons follow. First, object placement sets the ceiling for any page-based reclaim policy, and under random placement that ceiling collapses once even a few percent of objects are hot. Second, a proactive reclaimer must measure what it actually saves and what it costs, because the reclaim interface does not report when it is only churning hot pages. Third, small experiments on shared cloud hardware need their own controls: here, swap readahead and a shared processor cache each produced results that looked like findings until a control run showed otherwise.

Natural next steps are to repeat the matrix on a machine where the workload and reclaim run on separate physical cores, to replace the synthetic workload with an allocator-driven one such as a key-value store, and to let hotness shift over time, which is the setting in which dynamic reorganization of the kind OBASE performs becomes necessary.

\bibliographystyle{abbrvnat}
\bibliography{references}

\end{document}